\documentclass[sigconf,nonacm]{acmart}

\setcopyright{none}
\renewcommand\footnotetextcopyrightpermission[1]{}
\usepackage{booktabs}
\usepackage{amsmath}
\usepackage{amsthm}
\usepackage{graphicx}

\newtheorem{proposition}{Proposition}
\newtheorem{lemma}{Lemma}
\newtheorem{definition}{Definition}

\begin{document}

\title{CaVE: Comparable-Value Mixture-of-Experts for Ranking Heterogeneous Conversions}

\author{Keerthi Gopalakrishnan}
\affiliation{%
  \institution{Walmart Global Tech}
  \city{Sunnyvale}
  \state{CA}
  \country{USA}
}
\email{keerthigkn@gmail.com}

\author{Aysenur Inan}
\affiliation{%
  \institution{Walmart Global Tech}
  \city{Sunnyvale}
  \state{CA}
  \country{USA}
}
\email{aysenur.corlu@gmail.com}

\author{Abhinav Prakash}
\affiliation{%
  \institution{Walmart Global Tech}
  \city{Sunnyvale}
  \state{CA}
  \country{USA}
}
\email{abhinav.prakash@walmart.com}

\author{Yokila Arora}
\affiliation{%
  \institution{Walmart Global Tech}
  \city{Sunnyvale}
  \state{CA}
  \country{USA}
}
\email{yokila.arora@walmart.com}

\author{Sushant Kumar}
\affiliation{%
  \institution{Walmart Global Tech}
  \city{Sunnyvale}
  \state{CA}
  \country{USA}
}
\email{sushant.kumar@walmart.com}

\author{Kannan Achan}
\affiliation{%
  \institution{Walmart Global Tech}
  \city{Sunnyvale}
  \state{CA}
  \country{USA}
}
\email{kannan.achan@walmart.com}

\renewcommand{\shortauthors}{Gopalakrishnan et al.}

\begin{abstract}
A promotional slot is often asked to pick one action among unlike
conversions: signing up for a subscription or a credit product
(binary), taking a delivery or completing transactions (counts), or
redeeming cash rewards (continuous dollars). Those labels do not share
a relevance scale, and they are not worth the same. Standard
learning-to-rank assumes that they do, so richer label spaces produce
more dispersed pairwise label-difference magnitudes and a shared
optimizer can allocate capacity by label resolution rather than user
affinity. Scalar per-type reweighting cannot compress that within-type
dispersion. We formalize this as \emph{heterogeneous entity ranking}
and present CaVE, a comparable-value mixture-of-experts that makes
expected-value ranking well-defined across types.

CaVE maps each raw label to a common conversion event so per-type
probabilities are comparable, pairs them with an externally estimated
causal value term, and routes a shared expert pool with a
type-conditioned gate so representations do not collapse. Two heads on
the same representation give a controllable value--coverage choice
(type mix in the slot).
\emph{CaVE-M} keeps value out of training, ranks by $\hat p\cdot V$
at scoring, attains the highest value-weighted NDCG ($0.762$) and
expected-value capture ($0.870$), and can retarget without retraining;
the product concentrates (coverage $0.332$). \emph{CaVE-V} folds value
into training so the live score is a learned utility $u$; it trades a
little value quality (vNDCG $0.691$, EV $0.855$) for broader coverage
($0.622$) and is what we deploy. A shared gate matches
CaVE-M on EV only by collapsing coverage to zero.

In a large-scale online A/B test against a conversion-optimized
production ranker, deployed CaVE-V lifted 30-day customer lifetime
revenue by $0.48\%$. High-value conversions rose, the low-value binary
type fell, and click-through per user rose $16\%$: exposure moves
toward conversions that are both likely and valuable, not merely
valuable, without collapsing onto a single type.
\end{abstract}


\maketitle

\section{Introduction}
\label{sec:intro}

Promotional slots on marketplaces and advertising platforms often
choose among structurally different user actions. The same slot may
offer a subscription or credit signup (binary), a delivery or a
transaction (integer counts), or a cash-reward redemption (continuous
dollars). These are not variants of one conversion: their success
labels live in incomparable spaces, and their incremental value
differs sharply. The ranker must still produce one ordered slate per
user.

This is not multi-task ranking (separate lists, combined losses) or
multi-objective ranking (several scores on one candidate). Candidates of
\emph{different} types compete in the \emph{same} decision: whether a
binary signup should outrank a usage count. We call this
\emph{heterogeneous entity ranking}. Throughout the paper we refer to
four production types by a fixed legend: Conversion~1 (count, high
value; delivery), Conversion~2 (continuous, high value; cash-reward
redemption), Conversion~3 (binary, low value; subscription or credit
signup), and Conversion~4 (count, low value; transactions). On a
representative slate the intended order is Conversion $1 \succ 2 \succ
3$, with Conversion~4 lowest. Product names appear only as this
motivating map; result figures use the Conversion~1--4 ids.

Standard pairwise and listwise objectives are driven by comparisons,
and the number of informative comparisons depends on label-space
richness. A type with many distinct label values yields a wider spread
of pairwise label-difference magnitudes than a binary type. Under a
shared optimizer the richer type can dominate the learning signal,
disadvantaging label-poor candidates even when their positive rate is
comparable. We call this \emph{label-space richness bias} and
characterize it in Section~\ref{sec:problem}, validating the
within-type dispersion mechanism in a controlled synthetic study
(Section~\ref{sec:synthetic}). In production, richness, positive rate,
and value co-vary, so we treat downstream mix shifts as observations
rather than as an isolated causal effect of richness
(Section~\ref{sec:limitations}).

The natural industrial fix---weighting each conversion type by its
business value---does not compress that dispersion. We prove that
scalar per-type reweighting leaves the coefficient of variation of
pairwise label differences unchanged
(Proposition~\ref{prop:reweight}). Reweighting \emph{can} still
reallocate total gradient mass across types, and empirically it is a
strong baseline on value-weighted NDCG (Table~\ref{tab:core}). What it
cannot do is change the \emph{shape} of each type's gradient
distribution; that requires a modeling correction, which is logically
prior to, and separate from, the question of what each conversion is
worth.

\begin{figure*}[t]
\centering
\includegraphics[width=\textwidth]{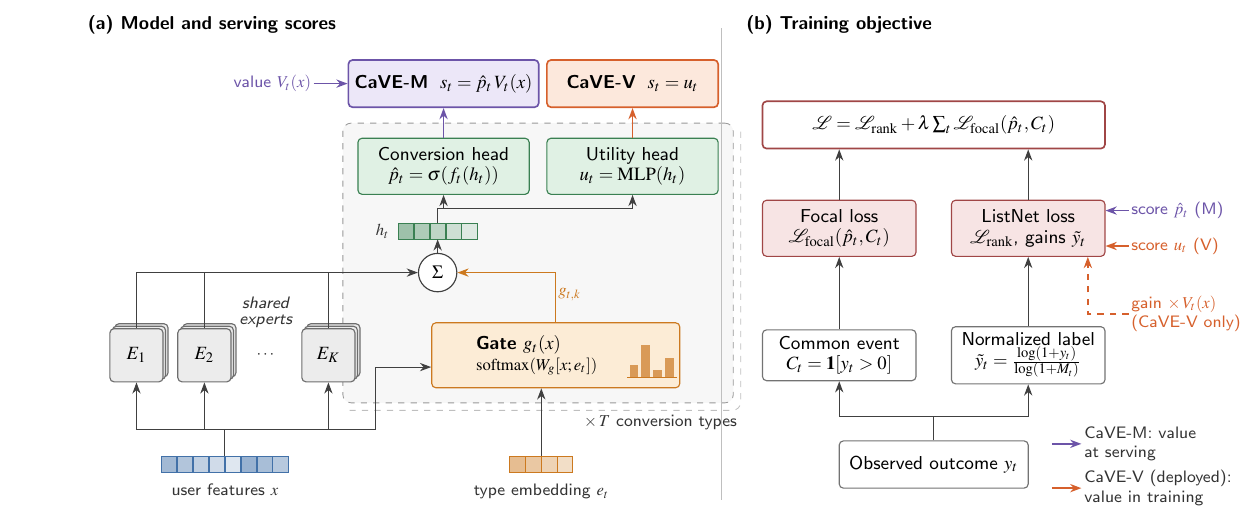}
\caption{CaVE architecture. (a) Shared experts $E_1,\dots,E_K$ are mixed
by an item-conditioned gate $g_t(x)$ that sees both the user features $x$
and the type embedding $e_t$, giving a type-specific representation $h_t$;
a shared gate on $x$ alone collapses to one representation
(Table~\ref{tab:diag}). Two heads sit on $h_t$: a conversion head
$\hat p_t = P(C_t{=}1\mid x,t)$ and a utility head $u_t=\mathrm{MLP}(h_t)$.
CaVE-M (purple) scores $\hat p_t\,V_t(x)$; CaVE-V (orange, deployed)
scores $u_t$. (b) Both variants train with a focal loss on the common
event $C_t$ and a ListNet loss with log-normalized gains $\tilde y_t$.
In CaVE-V, $V_t(x)$ scales the ListNet gains, so value enters training
rather than serving.}
\Description{Two-panel block diagram of the CaVE model and its training objective.}
\label{fig:arch}
\end{figure*}

This separation motivates our architecture. CaVE
(Figure~\ref{fig:arch}) factorizes the expected-value ranking
objective into (i)~a conversion probability that is comparable across
heterogeneous types and (ii)~an incremental-value term that prices
each conversion. Label normalization and per-type focal heads produce
the comparable probabilities; item-conditioned mixture-of-experts
gating supplies the type-specific representations that a shared gate
cannot. Two heads read the same hidden state $h_t$. In
\textbf{CaVE-M}, $V$ is unused in training and applied only at scoring
as $\hat p_t\cdot V_t$. In \textbf{CaVE-V}, $V$ weights the ranking
loss on a learned utility $u_t=\mathrm{MLP}(h_t)$, and the live score
is $u_t$---not $\hat p_t\cdot V_t$. CaVE-M is the stronger value
ranker (vNDCG $0.762$, EV $0.870$) and the head used for $V$-swap
retargeting; it concentrates (coverage $0.332$). CaVE-V is deployed
because it preserves coverage ($0.622$) at vNDCG $0.691$. CaVE is not
proposed
as a new mixture-of-experts model; it is the architecture that
\emph{falls out} of the comparability requirement our analysis
establishes.

A multi-week A/B test against a conversion-optimized production ranker
shows the deployed head is not a uniform win: Conversion~1 $+2.70\%$
and Conversion~2 $+1.20\%$ (both significant), Conversion~3 $-0.60\%$
(significant), Conversion~4 $+0.40\%$ (not significant), with
30-day customer lifetime revenue $+0.48\%$ and CTR $+16\%$.

\smallskip
\noindent\textbf{Contributions.}
\begin{itemize}
\item We formalize \emph{heterogeneous entity ranking}, in which
candidates of different conversion types with incomparable label
spaces compete in one ranking decision, and distinguish it from
multi-task and multi-objective ranking (Section~\ref{sec:problem}).
\item We identify \emph{label-space richness bias} and prove that
scalar importance reweighting cannot compress within-type gradient
dispersion (Proposition~\ref{prop:reweight}); a synthetic study
reproduces that invariance (Section~\ref{sec:synthetic}).
\item We present CaVE, which factorizes expected value into a
cross-type conversion probability and an incremental-value term, with
two scoring rules: CaVE-M ranks by $\hat p_t V_t$; CaVE-V ranks by a
value-trained utility $u_t$ (Section~\ref{sec:model}).
\item We evaluate the value/coverage trade-off against conversion,
reweighting, and MoE baselines, and report an online A/B test
(Sections~\ref{sec:experiments}--\ref{sec:deployment}).
\end{itemize}

\section{Problem Formulation}
\label{sec:problem}

\subsection{Heterogeneous Entity Ranking}

For a user with features $x \in \mathcal{X}$, the platform must rank a
slate of candidate conversion types $\mathcal{T} = \{1, \dots, T\}$.
Each type $t$ has an outcome label $y_t \in \mathcal{Y}_t$, and the
label spaces are heterogeneous: $\mathcal{Y}_i \not\equiv
\mathcal{Y}_j$ for $i \neq j$. Throughout the paper we use a fixed
legend. Figures, tables, the online test, and
Appendix~\ref{app:calibration} refer to types by these ids, not by
product name:
\begin{equation}
\begin{aligned}
\mathcal{Y}_1 &= \{0,1,2,\dots\} && \text{(Conv.~1: count; high causal value)},\\
\mathcal{Y}_2 &= \mathbb{R}_{\geq 0} && \text{(Conv.~2: continuous; high causal value)},\\
\mathcal{Y}_3 &= \{0,1\} && \text{(Conv.~3: binary; low causal value)},\\
\mathcal{Y}_4 &= \{0,1,2,\dots\} && \text{(Conv.~4: count; low causal value)}.
\end{aligned}
\end{equation}
In the production setting these are, respectively, delivery usage,
cash-reward redemption, subscription or credit signup, and
transactions. Causal incremental value is ordered Conversion~1
$\succ$ Conversion~2 $\succ$ Conversion~3 $\succ$ Conversion~4.

\begin{definition}[Heterogeneous entity ranking]
Given a user $x$ and candidate types $\mathcal{T}$ with pairwise
non-equivalent label spaces $\{\mathcal{Y}_t\}$, produce a single
ranking of $\mathcal{T}$ that orders candidates of different types
against one another under a common objective.
\end{definition}

This differs from multi-task ranking, where each task has its own
ranked list and losses are combined but candidates never compete
across tasks, and from multi-objective ranking, where a single
candidate is scored on several objectives. Here, heterogeneous-typed
candidates occupy one slate and one decision.

\subsection{A Common Event for Comparability}
\label{sec:event}

Because the raw labels are incomparable, we first map each to a common
binary \emph{conversion event} $C_t \in \{0,1\}$ indicating whether a
conversion of type $t$ occurred:
\begin{equation}
\label{eq:event}
y_t \in \mathcal{Y}_t \;\longmapsto\; C_t = \mathbb{1}[y_t > 0]
\;\longmapsto\; P(C_t = 1 \mid x, t).
\end{equation}
The event ``a conversion of type $t$ occurs'' has the same semantics
across types, so estimates of $P(C_t=1\mid x,t)$ are comparable as
probabilities in a way that the raw labels are not. This mapping is
the foundation of the factorization in Section~\ref{sec:model};
without it, per-type scores would not represent a common event and
could not be ordered against one another.

\subsection{Label-Space Richness Bias}

Consider a pairwise ranking loss over training examples of a given
type. Let $\tilde{y}_t$ be the concave-normalized label of
Section~\ref{sec:model}, and let $\mathcal{D}_t$ be the empirical
multiset of nonzero pairwise absolute differences among type-$t$
training examples:
\begin{equation}
\label{eq:disp}
\mathcal{D}_t = \bigl\{\, |\tilde{y}_t^{(i)} - \tilde{y}_t^{(j)}| :\;
i < j,\; \tilde{y}_t^{(i)} \neq \tilde{y}_t^{(j)} \,\bigr\}.
\end{equation}
Write $\mathrm{CV}(\mathcal{D}_t) = \mathrm{sd}(\mathcal{D}_t) /
\mathrm{mean}(\mathcal{D}_t)$ for the coefficient of variation of this
multiset, a scale-invariant measure of pairwise-difference diversity.
A pairwise ranking loss weights each informative pair by a function of
$|\tilde{y}_t^{(i)}-\tilde{y}_t^{(j)}|$, so $\mathrm{CV}(\mathcal{D}_t)$
is the object we measure; Figure~\ref{fig:richness} does not plot
backpropagated gradient norms.

A binary type admits a single difference magnitude, so every
informative pair contributes the same gradient and
$\mathrm{CV}(\mathcal{D}_t) = 0$. A count or continuous type admits
many, producing a wide spread of pairwise label-difference magnitudes
and, through the pair weights, of gradient magnitudes. Under a shared
optimizer the richer type can dominate the learning signal. We isolate
this under equal positive rate in Section~\ref{sec:synthetic}; in
production, richness, positive rate, and value co-vary.

\begin{proposition}[Within-type dispersion is invariant to scalar reweighting]
\label{prop:reweight}
Let each type's contribution to the loss be scaled by a positive
per-type scalar $w_t > 0$. Then for every type $t$,
$\mathrm{CV}(w_t \mathcal{D}_t) = \mathrm{CV}(\mathcal{D}_t)$ and
$|w_t \mathcal{D}_t| = |\mathcal{D}_t|$.
Scalar importance reweighting therefore cannot compress
\emph{within-type} gradient dispersion. It can still reallocate total
gradient mass across types.
\end{proposition}

\begin{proof}
Multiplication by $w_t > 0$ is a bijection on $\mathbb{R}_{>0}$,
preserving cardinality of the support. For the coefficient of
variation, $\mathrm{sd}(w_t X) = w_t\,\mathrm{sd}(X)$ and
$\mathrm{mean}(w_t X) = w_t\,\mathrm{mean}(X)$, so their ratio is
unchanged.
\end{proof}

Proposition~\ref{prop:reweight} is an impossibility result for a
specific industrial response---scalar per-type weights---as a fix for
dispersion. It does not claim that no weighting scheme can help
allocation across types; Table~\ref{tab:core} shows that
value-reweighting is a strong baseline on value-weighted NDCG. It
motivates a correction that changes the \emph{shape} of
$\mathcal{D}_t$, which is what concave label normalization provides
(Section~\ref{sec:model}). Whether the disparity hurts ranking is a
capacity-and-data question; we do not treat production suppression as
an isolated causal effect of richness
(Section~\ref{sec:limitations}).

\section{The CaVE Model}
\label{sec:model}

\subsection{Expected-Value Factorization}
CaVE-M ranks candidates by expected value, factorized as
\begin{equation}
\label{eq:factor}
\mathrm{EV}(t \mid x) \;=\; \underbrace{P(C_t = 1 \mid x, t)}_{\text{comparable
probability}} \;\times\; \underbrace{V_t(x)}_{\text{incremental value}} .
\end{equation}
We take $V_t(x)$ to be the estimated incremental 30-day customer
lifetime revenue of a conversion of type $t$ \emph{given that the
conversion occurs} (Section~\ref{sec:value}), and $\hat p_t$ to
estimate $P(C_t=1\mid x,t)$ under being shown in the slot. Then
Eq.~\eqref{eq:factor} is the expected incremental value of promoting
type $t$, and it is CaVE-M's scoring rule. CaVE-V does not multiply by
$V$ at scoring: value already entered by shaping a learned utility
head $u_t$ during training, and the deployed ranker sorts by $u_t$
directly. The product in Eq.~\eqref{eq:factor} is only meaningful if
the probabilities are comparable across types (the common event,
Section~\ref{sec:event}). Appendix~\ref{app:calibration} checks that
the heads track observed conversion rates closely enough for this use,
with larger error on rarer types.

\subsection{Cross-Type Comparable Probabilities}
\paragraph{Label normalization.} We map each raw label to $[0,1]$ with
a concave transform, $\tilde{y}_t = \log(1 + y_t)/\log(1 + M_t)$,
where $M_t$ is a per-type ceiling. Unlike a scalar reweight, the
concave transform compresses the heavy tail of a rich label space and
reduces $\mathrm{CV}(\mathcal{D}_t)$, attacking the dispersion that
Proposition~\ref{prop:reweight} shows reweighting cannot touch.

\paragraph{Per-type heads.} Each type has a calibration head producing
$\hat{p}_t = \sigma(f_t(h_t))$ trained with a focal objective, with
$\alpha_t$ set inversely to the type's positive rate. Focal loss is
used here as an imbalance correction that yields a probability of the
common event $C_t$. Because it is not a proper scoring rule, we do not
assume calibration from the objective; we verify it empirically in
Appendix~\ref{app:calibration}. CaVE-V additionally attaches a utility
MLP $u_t = \mathrm{MLP}(h_t)$. Value weights the listwise loss on
$\{u_t\}$ during training, so at scoring CaVE-V ranks by $u_t$
directly. CaVE-M uses only the calibration head and ranks by
$\hat p_t\cdot V_t(x)$.

\begin{lemma}[Order preservation under strictly monotone maps]
\label{lem:monotone}
If a strictly monotone transform is applied to a \emph{single}
per-type score, the within-type ranking is preserved.
\end{lemma}

Lemma~\ref{lem:monotone} is the usual fact that a monotone map cannot
reorder one list. It does \emph{not} imply that post-hoc per-type maps
cannot change a \emph{joint} slate: different maps on different types
can. The reason we train the focal heads jointly with the experts is
representational: once richness bias has starved a type in $h_t$, a
post-hoc map of a frozen score cannot restore information the backbone
never learned. Joint training lets type-specific supervision shape the
representation rather than only relabeling it.

\subsection{Item-Conditioned Mixture-of-Experts}
CaVE routes a shared expert pool with a gate conditioned on the
conversion type, $g_{t}(x) = \mathrm{softmax}(W_g [\, x \,;\, e_t
\,])$ and $h_t = \sum_{k} g_{t,k}(x)\, E_k(x)$, where $e_t$ is a
learned type embedding. A gate that sees only user features produces
identical routing for all types and collapses to a single shared
representation $h_t$.

\begin{lemma}[Gate collapse]
\label{lem:collapse}
If the gate receives identical inputs for all types (a shared gate on
user features alone), the routing distribution is identical across
types and the model cannot form type-specific representations $h_t$.
\end{lemma}

We confirm Lemma~\ref{lem:collapse} empirically: a shared-gate variant
collapses inter-type routing divergence to zero and recommends a
single type to all users (Section~\ref{sec:experiments}).
Item-conditioning is the minimal fix, not a new MoE. CaVE-M's
coverage $0.332$ is concentration on high-$V$ types, which is distinct
from this collapse.

\subsection{Incremental Value as a Modular Term}
\label{sec:value}
The value term $V_t(x)$ is the incremental 30-day customer lifetime
revenue (CLTR) attributable to a conversion of type $t$ \emph{if the
offer is shown and the user converts}, supplied by an external
measurement pipeline. The value term can enter in two ways. In the
\emph{value-in-training} mode (CaVE-V), value weights the ranking loss
on the utility head $u_t$; scoring ranks by $u_t$ and does not multiply
by $V$. That training signal is what preserves coverage at deployment;
it does not maximize vNDCG or raw EV capture. In the
\emph{scoring-time} mode (CaVE-M), $V_t(x)$ enters only through
Eq.~\eqref{eq:factor} at inference, so the same trained probability
model can be retargeted without retraining. The $\hat p\cdot V$ product
is the stronger value ranker (vNDCG $0.762$, EV $0.870$) because it
concentrates on high-$V$ types. We treat the value estimates as fixed inputs and do
not claim to improve their estimation. For each action the pipeline
contrasts converters against matched eligible non-takers and uses a
doubly-robust estimator under unconfoundedness given the matched
covariates. Residual confounding is a limitation inherited by any
downstream use of these weights.

\subsection{Training Objective}
\label{sec:loss}
Both modes use a listwise ranking loss over scores plus a focal term
on the common event. CaVE-M leaves value out of training and ranks the
calibration head:
\begin{equation}
\label{eq:loss}
\mathcal{L} = \mathcal{L}_{\text{rank}}\bigl(\{\hat{p}_t\}, \{\tilde{y}_t\}\bigr)
+ \lambda \sum_{t} \mathcal{L}_{\text{focal}}(\hat{p}_t, C_t).
\end{equation}
CaVE-V uses the same skeleton but ranks a learned utility head, with
each candidate's per-item gain in the listwise loss scaled by its
incremental value:
\begin{equation}
\label{eq:cavev}
\mathcal{L}^{\mathrm{V}} = \mathcal{L}_{\text{rank}}\bigl(\{u_t\}, \{\tilde{y}_t\}; \{V_t\}\bigr)
+ \lambda \sum_{t} \mathcal{L}_{\text{focal}}(\hat{p}_t, C_t),
\end{equation}
where $V_t(x)$ multiplies the per-item gain of type $t$ inside
$\mathcal{L}_{\mathrm{rank}}$ and thereby shapes $u_t$. Because
$V_t(x)$ is conversion-conditional and $\hat p_t$ estimates conversion
if shown, their product is the expected incremental value of surfacing
type $t$ to user $x$. At inference the modes diverge: CaVE-V ranks by
$u_t$ (value already baked in); CaVE-M ranks by
$\hat{p}_t\cdot V_t(x)$. Multiplying CaVE-V by $V$ again at serving
would double-count. The $\hat p\cdot V$ head attains the highest vNDCG
and EV but concentrates; the utility head preserves coverage
(Section~\ref{sec:experiments}).

\section{Synthetic Validation of the Mechanism}
\label{sec:synthetic}

Production data cannot isolate richness bias, because label richness
co-varies with positive rate and value. We therefore construct a
controlled synthetic study that varies label richness \emph{alone}.
Four conversion types---binary, ordinal-3, ordinal-5, and
continuous---are generated from a single shared propensity, so their
positive rates are equal by construction ($\pi \approx 0.41$) and any
difference across types is attributable to label richness.

\begin{figure}[t]
\centering
\includegraphics[width=0.9\columnwidth]{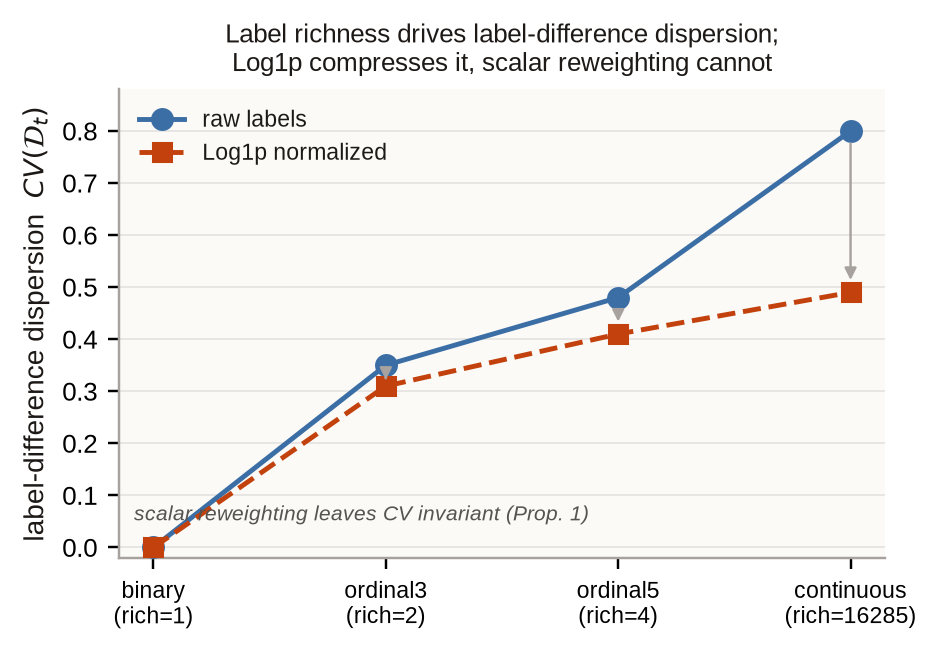}
\caption{Controlled synthetic study at equal positive rate.
Label-difference dispersion $\mathrm{CV}(\mathcal{D}_t)$ grows with
label richness (blue); concave Log1p normalization compresses it
(orange). Scalar reweighting leaves the same series unchanged
(Proposition~\ref{prop:reweight}; not plotted: $\mathrm{CV}$ moves by
$<0.4\%$ over a $1000\times$ scale range).}
\label{fig:richness}
\end{figure}

Figure~\ref{fig:richness} reports $\mathrm{CV}(\mathcal{D}_t)$ of
empirical pairwise label-difference magnitudes versus richness.
Label-difference dispersion rises monotonically with label richness
(from $0$ for binary to $0.80$ for continuous). Scalar reweighting
leaves this dispersion invariant---across a $1000\times$ range of
scale, $\mathrm{CV}$ changes by less than $0.4\%$---while concave
Log1p normalization compresses it substantially (from $0.80$ to $0.49$
for the continuous type). This isolates, under equal positive rate,
both the dispersion pathology and why normalization (not reweighting)
is the remedy for it. Equal-$\pi$ richness alone did not measurably
degrade the binary type's ranking; the downstream
consequence---suppression of label-poor candidates---is observed on
production traffic in Figure~\ref{fig:exposure}, where richness,
prevalence, and value co-vary.

\section{Experiments}
\label{sec:experiments}

\subsection{Setup}
We evaluate on a large e-commerce platform. The slate comprises the
four conversion types of Section~\ref{sec:problem}. We report
conversion ranking quality (NDCG@2), value-ranking quality
(value-weighted NDCG and expected value captured),
and---because our central claim concerns cross-type
allocation---coverage, per-type top-1 exposure, and gate divergence.
Value-weighted NDCG (vNDCG) is the primary \emph{value-ranking} metric
because, unlike raw expected-value capture, it cannot be inflated by
collapsing onto the single highest-value type. EV ratio is reported
alongside coverage; we do not treat EV as a standalone winner
condition. The slot exposes two positions, so metrics are @2.
Definitions and architecture sizes are in Appendix~\ref{app:metrics}.
Tables~\ref{tab:core}--\ref{tab:diag} are single-run point estimates on
a large proprietary test set; we read only sizeable gaps as
meaningful.

\subsection{Baselines and Ablations}
We compare, matching the rows of Tables~\ref{tab:core}
and~\ref{tab:diag}: (1)~a conversion-optimized neural ranker (Neural
LTR); (2)~importance reweighting by value; (3)~MMoE with per-type
gates; (4)~MMoE with a shared gate (the gate-collapse condition);
(5)~CaVE-core (item-conditioned MoE and focal heads, no value in
ranking); (6)~CaVE-core with a cross-item Transformer; (7)~a CaVE
variant that injects value through a different loss parameterization
(value-in-loss); and the two deployable modes, (8)~CaVE-M (value at
scoring) and (9)~CaVE-V (value in training).

\subsection{Core Results}
Table~\ref{tab:core} is a value/coverage trade-off, not a uniform win.
CaVE-M ($\hat p_t\cdot V_t$ at scoring) is the strongest value ranker:
vNDCG $0.762$ and EV $0.870$, above importance reweighting ($0.709$
vNDCG). Ranking purely by expected value concentrates on high-value
types (coverage $0.332$). CaVE-V (value in training, rank by $u$)
gives up a little value quality (vNDCG $0.691$, EV $0.855$) but nearly
doubles coverage ($0.622$). Conversion NDCG falls relative to
CaVE-core ($0.747 \to 0.68$--$0.71$), the expected consequence of
ranking by value rather than conversion likelihood. Item-conditioned
gating alone (CaVE-core) tracks the conversion-based ranker closely;
the value term, not the mixture-of-experts, drives the value gains,
and the gating exists to avoid the routing collapse of
Lemma~\ref{lem:collapse} rather than to improve ranking accuracy. We
deploy CaVE-V for coverage, not because it maximizes vNDCG. CaVE-M is
the recommended choice when the objective must be swapped without
retraining.

\begin{table}[t]
\centering
\caption{Core results. vNDCG is the primary value-ranking metric
(CaVE-M is highest). EV ratio must be read with coverage: CaVE-M
concentrates ($0.332$); CaVE-V is deployed at coverage $0.622$. Bold
marks the column-wise extremum that the paper actually claims.}
\label{tab:core}
\small
\setlength{\tabcolsep}{4pt}
\resizebox{\columnwidth}{!}{%
\begin{tabular}{lccccc}
\toprule
Method & NDCG@2 & vNDCG@2 & EV ratio & Coverage & Gate div. \\
\midrule
Neural LTR          & 0.744 & 0.678 & 0.646 & 0.601 & --    \\
Importance reweight & 0.729 & 0.709 & 0.734 & 0.556 & --    \\
CaVE-core           & 0.747 & 0.680 & 0.657 & 0.596 & 0.887 \\
CaVE-M (scoring)    & 0.708 & \textbf{0.762} & \textbf{0.870} & 0.332 & 0.386 \\
\textbf{CaVE-V (training)} & 0.681 & 0.691 & 0.855 & \textbf{0.622} & 0.424 \\
\bottomrule
\end{tabular}}
\end{table}

\subsection{Diagnostic Arms and Ablations}
\begin{figure}[t]
\centering
\includegraphics[width=\columnwidth]{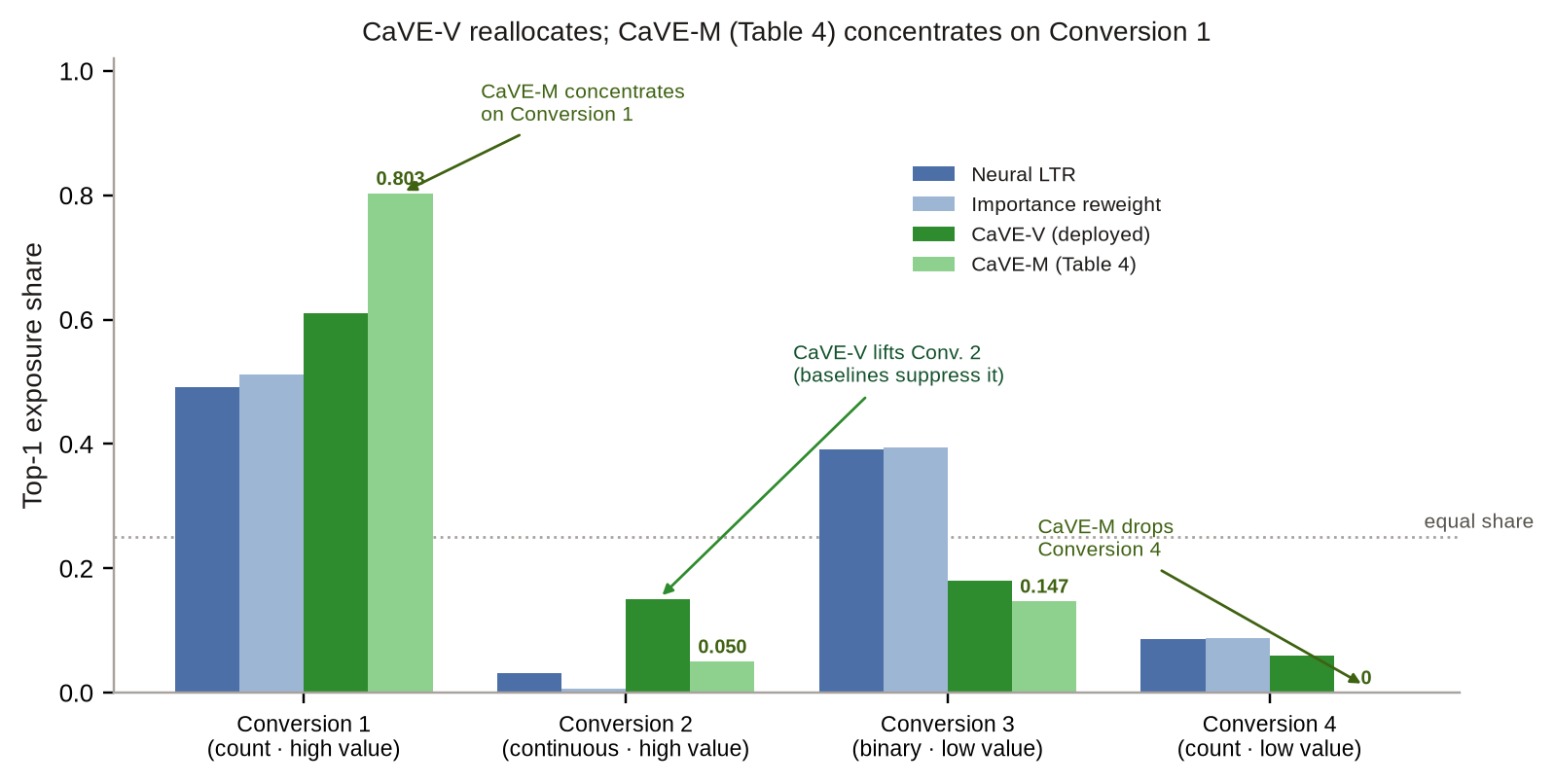}
\caption{Per-type top-1 exposure share, using the
Section~\ref{sec:problem} legend. CaVE-V keeps every type served
(coverage $0.62$) and lifts Conversion~2. CaVE-M bars are the frozen
$\hat p\cdot V^{\mathrm{CLTR}}$ mix of Table~\ref{tab:retarget}:
concentration on Conversion~1 ($0.803$), Conversion~2 unchanged at
$0.05$, Conversion~4 dropped to $0$ (coverage $0.332$).
Concentration is value-aware, not collapse.}
\label{fig:exposure}
\end{figure}

\begin{figure}[t]
\centering
\includegraphics[width=\columnwidth]{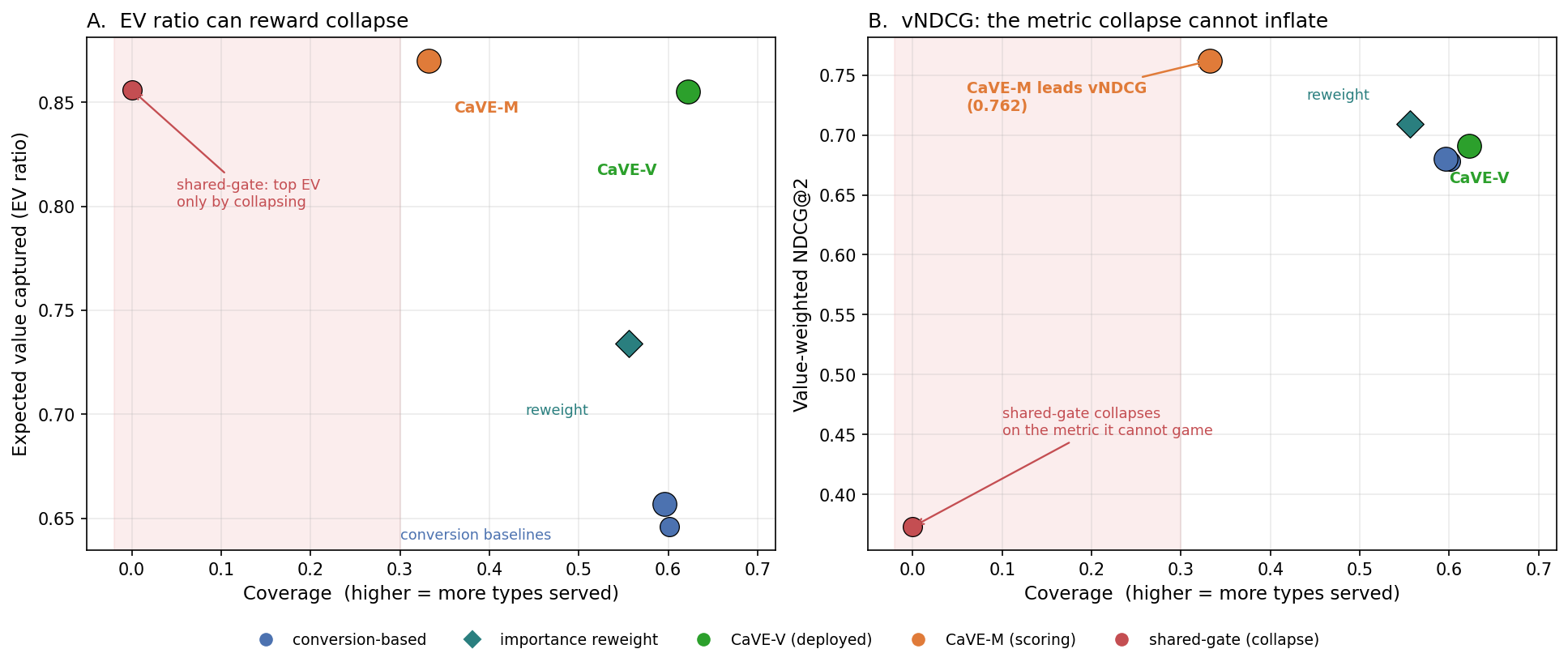}
\caption{Value capture versus coverage. \emph{Left:} EV ratio can be
inflated by collapse---the shared-gate model (coverage $0$) attains a
top EV ratio. CaVE-M sits at EV $0.870$, coverage $0.33$; CaVE-V at EV
$0.855$, coverage $0.62$. \emph{Right:} vNDCG penalizes collapse
(shared-gate $0.373$); CaVE-M leads ($0.762$).}
\label{fig:results}
\end{figure}

Table~\ref{tab:diag} and Figure~\ref{fig:results} report the diagnostic
arms. Three findings support our design. First, the shared-gate
multi-task variant drives inter-type routing divergence and coverage
to exactly zero, assigning a single conversion type to all
users---an empirical confirmation of Lemma~\ref{lem:collapse};
item-conditioning the gate is necessary, not incidental. Second,
adding a cross-item Transformer to CaVE-core changes NDCG by less than
$0.001$ at the precision of Table~\ref{tab:diag} (both round to
$0.747$), so we omit it as adding cost without benefit. Third, the two
CaVE modes trade value against coverage: CaVE-M leads vNDCG
($0.762$) and EV ($0.870$) at coverage $0.332$ and is the modular
head; CaVE-V is at vNDCG $0.691$, EV $0.855$, coverage $0.622$ and is
what we ship. CaVE-M's greedy $\hat p\cdot V$ mix
(Table~\ref{tab:retarget}, Figure~\ref{fig:exposure}) concentrates on
Conversion~1 ($0.803$) and drops Conversion~4 to zero; Conversion~2
stays near $5\%$, unchanged from $\hat p$-only. That is value ranking,
not shared-gate collapse (one type irrespective of $V$). CaVE-V keeps
every type served and lifts Conversion~2 (continuous, high value) from
under $3\%$ to $15\%$ (Figure~\ref{fig:exposure}). This must be read
against the \emph{degenerate} models: the shared-gate variant attains
a comparable EV ratio ($0.856$) only by collapsing coverage to zero,
and vNDCG---which a collapsed ranker cannot inflate---separates the
two cases (CaVE-M $0.762$; shared-gate $0.373$). Value-in-loss is
numerically close to an earlier CaVE-V parameterization (coverage
$0.449$); we report it as a nearby loss, not as collapse.

\begin{table}[t]
\centering
\caption{Diagnostic arms, with CaVE-V and CaVE-M copied from
Table~\ref{tab:core}. Shared-gate is fully degenerate (coverage and
gate divergence $=0$). EV capture alone would rank that collapsed
model first, which is why we pair EV with vNDCG and coverage.}
\label{tab:diag}
\small
\setlength{\tabcolsep}{4pt}
\resizebox{\columnwidth}{!}{%
\begin{tabular}{lccccc}
\toprule
Method & NDCG@2 & vNDCG@2 & EV ratio & Coverage & Gate div. \\
\midrule
MMoE (per-type gate)       & 0.747 & 0.678 & 0.651 & 0.600 & 0.650 \\
CaVE $+$ Transformer       & 0.747 & 0.679 & 0.644 & 0.603 & 0.540 \\
MMoE (shared gate)         & 0.440 & 0.373 & 0.856 & \textbf{0.000} & \textbf{0.000} \\
CaVE, value-in-loss        & 0.671 & 0.690 & 0.850 & 0.449 & 0.472 \\
\midrule
\emph{CaVE-V} (ref.)       & 0.681 & 0.691 & 0.855 & 0.622 & 0.424 \\
\emph{CaVE-M} (ref.)       & 0.708 & \textbf{0.762} & 0.870 & 0.332 & 0.386 \\
\bottomrule
\end{tabular}}
\end{table}

\section{Online Deployment}
\label{sec:deployment}

We deployed CaVE-V against the incumbent conversion-optimized
production ranker over a multi-week window. Table~\ref{tab:ab} reports
relative lifts. Absolute converter counts are omitted because control
and test traffic are not a 50/50 split; we report relative
conversion-rate lifts, which are identified under the experiment.
Per-type entries use the Section~\ref{sec:problem} legend.

\paragraph{Primary metric.} 30-day customer lifetime revenue rose
$0.48\%$ (significant). This is the quantity $V_t$ is estimated to
capture, and it is the online result that corresponds to the offline
EV comparison.

\paragraph{Engagement and multi-type use.} Click-through per user rose
$16\%$ (significant). The share of users who converted on more than
one type rose $0.3\%$ (significant), consistent with movement toward
multi-type conversion rather than collapse onto a single type.

\paragraph{Per-type conversion rates.} Relative to production,
Conversion~1 (high causal value) rose $2.7\%$ (significant) and
Conversion~2 (high causal value, continuous) rose $1.2\%$
(significant). Conversion~4 (low causal value) rose $0.4\%$ (not
significant). Conversion~3 (low causal value, binary) declined
$0.60\%$ (significant). The mix therefore does \emph{not} match a
story in which a single already-prevalent type is the sole winner:
30-day CLTR still rises while the low-value binary conversion falls
slightly and the highest- and high-value conversions rise. That
pattern is consistent with ranking by a utility $u$ that was shaped by
$V_t$ in training, rather than by ignoring convertibility.
Click-through rose rather than fell, which would be unexpected if
value ranking had assigned the highest-value type to every user
regardless of whether that user is likely to convert.

\paragraph{Deployed configuration.} The online system uses CaVE-V
because it preserves coverage. CaVE-M attains the highest vNDCG but
concentrates; it is available when the objective must change without
retraining; we did not run a value-swap A/B in this test. Table~\ref{tab:retarget} is a greedy $\arg\max$ stress test
on frozen CaVE-M, \textbf{not} the deployed mix: $\hat p$ only spreads
exposure (coverage $0.60$); $\hat p\cdot V^{\mathrm{CLTR}}$
concentrates on Conversion~1 (coverage $0.332$); $V'$ that upweights
Conversion~2 (cash rewards) raises that type $0.05\to 0.22$.
Conversion~4 hits $0$ under pure value $\arg\max$; that is greedy
selection on this test set, not shared-gate collapse (the gate still
produces $\hat p_4$). Deployed CaVE-V keeps Conversion~4 in the mix,
and a coverage floor can be added when exploration is required.

\begin{table}[t]
\centering
\caption{Online A/B vs the conversion-optimized production ranker.
Per-type entries are relative conversion-rate lifts, labeled by the
Section~\ref{sec:problem} legend. CLTR is the primary metric.
Conversion~3 is the low-value binary type; a significant drop is
consistent with the value objective.}
\label{tab:ab}
\small
\setlength{\tabcolsep}{5pt}
\begin{tabular}{lcc}
\toprule
Metric & Relative lift & Significant \\
\midrule
\multicolumn{3}{l}{\emph{Per-type conversion rate}} \\
\quad Conversion 1 (count, high value)      & $+2.70\%$ & yes \\
\quad Conversion 2 (continuous, high value) & $+1.20\%$ & yes \\
\quad Conversion 3 (binary, low value)      & $-0.60\%$ & yes \\
\quad Conversion 4 (count, low value)       & $+0.40\%$ & no  \\
\midrule
\multicolumn{3}{l}{\emph{Aggregate outcomes}} \\
\quad Click-through per user                 & $+16\%$   & yes \\
\quad Multi-type converters                  & $+0.30\%$ & yes \\
\quad \textbf{Incremental 30-day CLTR}       & $\mathbf{+0.48\%}$ & \textbf{yes} \\
\bottomrule
\end{tabular}
\end{table}

\begin{table}[t]
\centering
\caption{Frozen CaVE-M retargeting (greedy $\arg\max$; not the deployed
mix). Only $V_t$ changes. $V'$ upweights Conversion~2 (cash rewards).
Conversion~4 $=0.000$ under value $\arg\max$ is greedy selection, not
gate collapse.}
\label{tab:retarget}
\small
\setlength{\tabcolsep}{6pt}
\begin{tabular}{lccc}
\toprule
Type & $\hat p$ only & $\hat p \cdot V^{\text{CLTR}}$ & $\hat p \cdot V'$ \\
\midrule
Conversion 1 (count, high)      & 0.530 & 0.803 & 0.704 \\
Conversion 2 (continuous, high) & 0.052 & 0.050 & 0.224 \\
Conversion 3 (binary, low)      & 0.329 & 0.147 & 0.072 \\
Conversion 4 (count, low)       & 0.089 & 0.000 & 0.000 \\
\midrule
Coverage ($1-\sum s_t^2$)       & 0.600 & 0.332 & 0.449 \\
\bottomrule
\end{tabular}
\end{table}

\section{Related Work}
\label{sec:related}

\paragraph{Learning to rank.} Pairwise and listwise
objectives---RankNet and
LambdaMART~\cite{burges2005ranknet,burges2010ranknet},
ListNet~\cite{cao2007listnet}, and direct metric
optimization~\cite{qin2010approxndcg,liu2009ltr}---assume candidates
carry comparable relevance labels. Our label-space richness bias is
precisely what arises when this assumption fails: candidates of
different types carry labels in different spaces, and the pairwise
gradient signal scales with label richness rather than relevance.

\paragraph{Mixture-of-experts and multi-task recommendation.} MoE
architectures~\cite{jacobs1991moe,shazeer2017moe} and their multi-task
form---MMoE~\cite{ma2018mmoe}, PLE~\cite{tang2020ple}, and shared-bottom
networks~\cite{caruana1997multitask}---route shared experts to several
\emph{tasks} with distinct outputs. They do not address candidates of
different types competing in one ranked slate, and, as we show
(Lemma~\ref{lem:collapse}), a gate that cannot condition on type
collapses to a single shared representation. CaVE's item-conditioned
gating is the minimal modification that avoids this collapse.

\paragraph{Probability heads and calibration.} Post-hoc
calibration~\cite{platt1999probabilistic,niculescu2005isotonic,guo2017calibration}
and focal training~\cite{lin2017focal} produce or reshape per-model
probabilities. In our setting the focal heads exist to estimate the
common event in Eq.~\eqref{eq:event}. Lemma~\ref{lem:monotone} only
preserves within-type order under a single monotone map; we rely on
joint training so type-specific supervision can shape $h_t$, and we
check the resulting probabilities in Appendix~\ref{app:calibration}.

\paragraph{Conversion modeling and computational advertising.} Click-
and conversion-rate
prediction~\cite{mcmahan2013ctr,chapelle2015simple,ma2018esmm} and
value modeling~\cite{wang2016ltv,covington2016youtube} optimize within
a single conversion type or objective. Closer to our setting, prior
work on the same kind of platform combines latent customer segmentation
with value-based recommendation in a two-stage model that handles
missing labels~\cite{gopalakrishnan2025latent}, and uses LLM-guided
semantic product-type attribution to scale campaign
ranking~\cite{che2026campaign}. These works do not rank conversions
whose labels occupy incomparable spaces against one another in one
slot. Heterogeneous entity
ranking---ordering structurally different conversions in one
slot---is an unaddressed sub-problem, and our factorization shows why
a single conversion or value model is insufficient.

\paragraph{Multi-objective and value-aware ranking.} Pareto-efficient
recommendation~\cite{ribeiro2012pareto,lin2019pareto} trades off
multiple objectives for a candidate, and value weighting reweights
losses by business worth. Proposition~\ref{prop:reweight} shows scalar
value weighting cannot compress within-type richness dispersion; our
contribution is to separate comparability (a modeling problem) from
value (a pricing problem) and address each.

\paragraph{Uplift and treatment-effect estimation.} Our value term is
an incremental effect estimated by uplift and
heterogeneous-treatment-effect methods---doubly-robust and debiased
estimation~\cite{chernozhukov2018double},
metalearners~\cite{kunzel2019metalearners}, propensity
adjustment~\cite{rosenbaum1983propensity}, and uplift
modeling~\cite{gutierrez2017uplift}. We \emph{consume} such estimates
as an external input rather than contributing to their estimation, and
treat their identifying assumptions as a stated limitation.

\section{Limitations}
\label{sec:limitations}
Our value weights are estimated under an unconfoundedness assumption
given matched covariates; residual confounding from unobserved
factors is possible and is inherited by any ranker that consumes them.
The synthetic study isolates the richness-bias \emph{dispersion}
mechanism under equal positive rate; the downstream suppression
outcome is demonstrated on production data, where richness, positive
rate, and value co-vary. The modular value layer assumes value is
additive per conversion type; objectives with cross-type interactions
would require modeling beyond the current factorization. CaVE-M's
retarget-without-retraining property is shown only offline
(Table~\ref{tab:retarget}); we did not run an online value-swap A/B
test. Per-type reliability is uneven
(Appendix~\ref{app:calibration}): rarer types have higher ECE, which
is a residual threat to cross-type comparability. Offline tables are
point estimates without confidence intervals.

\section{Conclusion}
\label{sec:conclusion}

We formalized heterogeneous entity ranking, identified label-space
richness bias as a candidate pathology, and showed that scalar
reweighting cannot compress within-type gradient dispersion. CaVE
separates cross-type comparability from value pricing, with two heads:
a learned utility $u$ for deployment (CaVE-V, coverage $0.622$) and
$\hat p\cdot V$ for modular retargeting (CaVE-M, highest vNDCG
$0.762$, concentrates at coverage $0.332$). Online, ranking by
incremental value improved 30-day CLTR without collapsing usage onto
a single conversion.

\appendix

\section{Per-Type Calibration}
\label{app:calibration}

\begin{figure}[t]
\centering
\includegraphics[width=0.85\columnwidth]{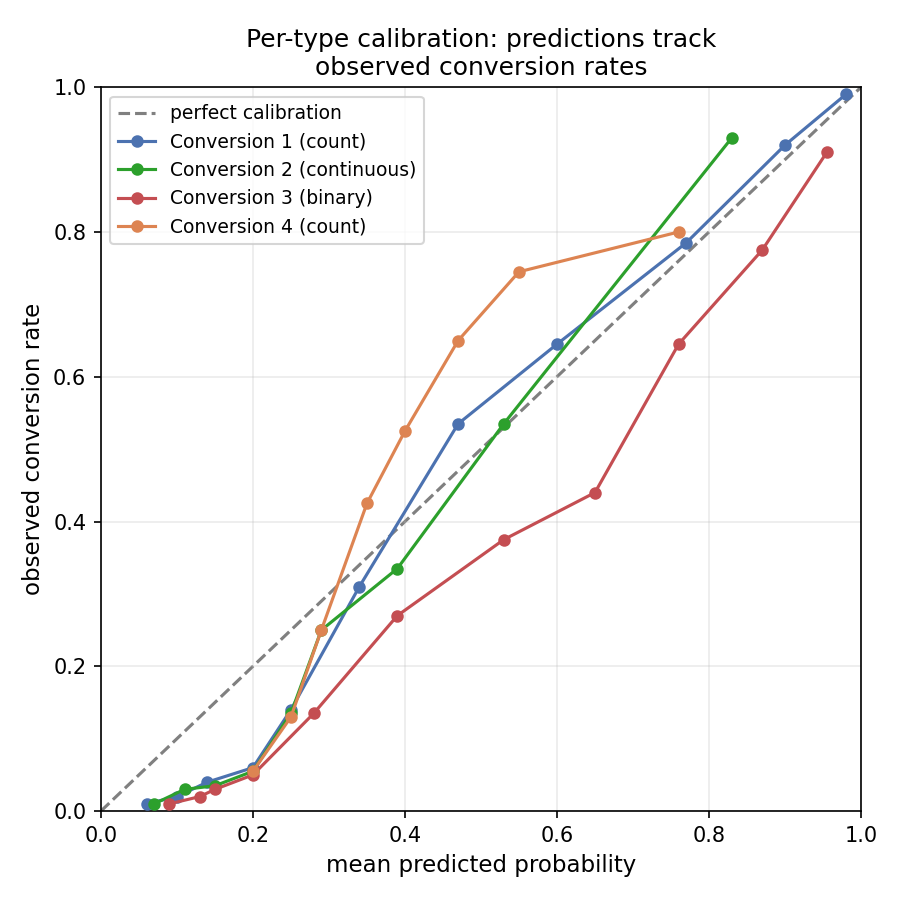}
\caption{Per-type reliability diagrams on held-out data, using the
Section~\ref{sec:problem} legend. Points on the diagonal indicate
perfect calibration. All types track the diagonal in the
low-probability regime where most candidates lie; separation appears
at higher predicted probability, where Conversion~3 (binary) is
over-confident (below the diagonal) and Conversion~4 (count) is
under-confident (above the diagonal). ECE values are in the appendix
text.}
\label{fig:calibration}
\end{figure}

The factorization $\hat p_t \cdot V_t$ needs $\hat p_t$ on a common
scale. Figure~\ref{fig:calibration} bins held-out predictions into
deciles. All four types track the diagonal at low probability, where
most candidates lie. At high $\hat p$, Conversion~3 (binary) is
over-confident (below the diagonal) and Conversion~4 (count) is
under-confident (above it); Conversions~1--2 stay nearer the diagonal.
ECE: $0.046$, $0.095$, $0.116$, $0.098$. Per-type temperature scaling
(Table~\ref{tab:temp}) tightens types with label signal
(Conversion~2: $0.095\to 0.007$) but barely moves the binary type
($0.116\to 0.114$, $T\approx 0.9$), matching a representational gap
rather than a scaling artifact (Section~\ref{sec:model}).

\begin{table}[t]
\centering
\caption{ECE before/after per-type temperature scaling
(Section~\ref{sec:problem} legend).}
\label{tab:temp}
\small
\begin{tabular}{lccc}
\toprule
Type (label class, value) & ECE & $T$ & ECE (scaled) \\
\midrule
Conversion 1 (count, high)      & 0.046 & 0.76 & 0.032 \\
Conversion 2 (continuous, high) & 0.095 & 0.50 & \textbf{0.007} \\
Conversion 3 (binary, low)      & 0.116 & 0.90 & 0.114 \\
Conversion 4 (count, low)       & 0.098 & 0.66 & 0.077 \\
\bottomrule
\end{tabular}
\end{table}

\section{Metrics and Protocol}
\label{app:metrics}

The slot exposes two positions, so metrics are @2. For ranked list
$\pi$, $C_{\pi(i)}\in\{0,1\}$ is the common event and $V_{\pi(i)}(x)$
the causal value. NDCG@2 uses binary gain $g_i=C_{\pi(i)}$. vNDCG@2
uses $g_i=C_{\pi(i)}V_{\pi(i)}(x)$; a collapsed always-highest-$V$
ranker scores poorly when that type's $C=0$ (shared-gate vNDCG
$0.373$). CaVE-M attains the highest vNDCG ($0.762$) and EV
($0.870$); CaVE-V is scored by $\arg\max_t u_t$.

\noindent\textbf{EV ratio.} Realized conversion $\bar p_t$ (held-out
rate, not $\hat p$) times $V_t$, relative to the oracle
$t^\star=\arg\max_t \bar p_t V_t$. The model choice is
$\arg\max_t \hat p_t V_t$ for CaVE-M and $\arg\max_t u_t$ for CaVE-V.

\noindent\textbf{Coverage.} Simpson index $1-\sum_t s_t^2$ on top-1
shares $s_t$. High EV with low coverage is concentration, not
collapse.

\noindent\textbf{Gate divergence.} Mean pairwise JS between $g_t(x)$
and $g_{t'}(x)$; identically $0$ for a type-blind gate.

\noindent\textbf{Listwise loss.} ListNet softmax cross-entropy.
CaVE-M ranks $\{\hat p_t\}$ in Eq.~\eqref{eq:loss}; CaVE-V ranks
$\{u_t\}$ and forms the target from $V_t\tilde y_t$.

\noindent\textbf{Protocol.} $K=4$ experts of width $128$, type
embedding $32$, $\lambda=0.5$, Adam ($10^{-3}$), on the order of
$10^{7}$ impressions. Tables~\ref{tab:core}--\ref{tab:diag} are point
estimates without confidence intervals.

\section*{Ethical Considerations}
This work ranks promotional offers by estimated incremental
contribution to customer lifetime revenue. Value-aware ranking can
steer users toward platform-profitable actions, amplify correlations
between historical spend and high-$V$ conversions, and be misused to
starve low-value types. CaVE-V mitigates gross collapse by preserving
coverage, but operators should set exposure floors, monitor per-type
mixes, and review $V$ for outcomes that proxy protected attributes.
Value estimates come from observational data under stated causal
assumptions and are not ground truth. Experiments use internal,
aggregated logs; no individual is identifiable in the reported
results. The online test followed the platform's experimentation and
privacy review.

\bibliographystyle{ACM-Reference-Format}
\bibliography{refs}

\end{document}